%% file: main.tex
\documentclass[namedreferences,hyperref,optionalrh]{spr-sola}
\usepackage{graphicx}        % For eps figures, newer & more powerfull
\usepackage{color}           % For color text: \color command
\usepackage{natbib}

\chardef\us=`\_

\begin{document}

\begin{frontmatter}
\title{A Real-time Simulation of Active Region Heating and
Emission with Implications for the Coronal Heating
Event Distribution}

\author[addressref={aff1},email={joseph.plowman@swri.org}]{\inits{J.}\fnm{Joseph}~\snm{Plowman}\orcid{0000-0001-7016-7226}}
\author[addressref={aff1},email={william.ashfield@swri.org}]{\inits{W.}\fnm{William}~\snm{Ashfield~IV}\orcid{0000-0002-6368-939X}}
\author[addressref={aff1},email={arpit.shrivastav@swri.org}]{\inits{A.~K.}\fnm{Arpit~Kumar}~\snm{Shrivastav}\orcid{0000-0001-9035-3245}}

\author[addressref={aff1},email={ritesh.patel@swri.org}]{\inits{R.}\fnm{Ritesh}~\snm{Patel}\orcid{0000-0001-8504-2725}}

\author[addressref={aff1},email={bibhuti.jha@swri.org}]{\inits{B.~K.}\fnm{Bibhuti~Kumar}~\snm{Jha}\orcid{0000-0003-3191-4625}}

\author[addressref={aff2},email={gilly@nwra.com}]{\inits{C.~R.}\fnm{Chris}~\snm{Gilly}\orcid{0000-0003-0021-9056}}

\author[addressref={aff1}, email={amir.caspi@swri.org}]{\inits{A.}\fnm{Amir}~\snm{Caspi}\orcid{0000-0001-8702-8273}}

\author[addressref={aff1}, email={momchil.molnar@swri.org}]{\inits{M.}\fnm{Momchil}~\snm{Molnar}\orcid{0000-0003-0583-0516}}

\address[id=aff1]{Southwest Research Institute, Boulder, Colorado, USA}

\address[id=aff2]{NorthWest Research Associates, Boulder, Colorado, USA}

\runningauthor{Plowman et al.}
\runningtitle{Active Region Heating}

\begin{abstract}
The heating the magnetically-structured solar corona remains one of the key unsolved questions in solar physics. Impulsive energy release at small spatial and temporal scales has been a leading candidate mechanism for decades, but has proven difficult to confirm observationally, in part because the signatures of individual events are below current instrumental resolution. Here, we present a simulation framework, beginning with data-driven 3D spatial reconstruction, that reproduces the visual appearance of an observed active region both spatially and temporally. We find that reproducing the temporal variation (dynamics) of the region requires a heating event distribution with significant energy in the nanoflare range, which we assess quantitatively via the distribution of detected brightenings in real and simulated data. We find a rather tight constraint on the power-law index of the heating distribution, greater than~1.9 and strictly less than~2.2, placing a majority of the heating of the studied active region in the nanoflare range. We also perform an initial investigation of steady heating with Thermal Non-Equilibrium (TNE) as an alternative to nanoflare-scale heating events, finding that this can also produce substantial fluctuations in plasma properties which can lead to variable observed emission; however, we argue that these same fluctuations are also likely to disrupt a proposed source of steady heating in the first place. These results demonstrate a broadly applicable data-driven methodology for constraining coronal heating models in realistic active region geometries.
\end{abstract}
\end{frontmatter}

\input{body.tex}

\bibliographystyle{spr-mp-sola}
\bibliography{nano} 

\end{document}

%% file: body.tex
\section{Introduction} \label{sec:intro}

    The heating of the solar corona is among the most longstanding and intriguing problems in solar physics. A leading hypothesis is that the heating is due to `nanoflares' --- short, localized injections of energy that appear to form a continuous energy spectrum with the large flares that can cause significant space weather events \citep{1993Kopp_Poletto_nanoflare, 2000Vekstein, Aschwanden2000ApJ, Klimchuk2006}. Often, these nanoflares are hypothesized to be caused by small-scale magnetic reconnection events reorganizing magnetic domains along tangled regions associated with small-scale flux concentrations on the solar photosphere. An alternative heating hypothesis is provided by Alfv\`en waves, which travel up from the photosphere into the corona and dissipate their energy through mechanisms such as phase mixing and turbulent cascade and are traditionally viewed as causing more continuous heating; as with so many things the answer may well be a combination of both mechanisms. For a detailed study that surveys both nanoflares and wave heating, see \cite{wave_heating_survey}. 
    
    This paper investigates whether, and to what extent, the heating of a coronal active region is intermittent rather than effectively continuous (i.e., the heating pulses are so rapid that the plasma response is not significantly different that steady state heating). The answer to this question can falsify (if intermittent heating is ruled out) the traditional nanoflare heating picture while being consistent with the traditional wave picture; alternatively (if continuous heating is ruled out) it can falsify the traditional wave picture while being consistent with the nanoflare picture (naturally, a wave scenario which produces identical heating events to a nanoflare scenario is not empirically distinguishable). One method of quantifying such heating is to simply measure regions of local excess emission (e.g., in hot emission lines; a large localized injection of heat will generally lead an excess of hot material which will in turn lead to an excess of emission in hotter emission lines) and compare it to the steady state emission of its surroundings --- a `peak-to-valley' topographic-type of analysis, such as that carried out by previous investigations \citep[e.g.,][]{ParnellJupp2000, AschwandenParnell2002}. This method typically works for larger flares, which are sufficiently infrequent that they do not overlap in time at the same pixel locations in the observations. The results of such analyses show a notable power-law distribution of number versus inferred event energy, one that has a spectral index that is approximately 2. That is, the number of heating or flare events (whether integrated or per unit volume and time) between energy $E$ and $E+dE$ is
    \begin{equation}\label{eq:powerlaw_energies}
        n(E) \propto E^{-\gamma}dE,
    \end{equation}
    where the exponent $\gamma$ is close to 2 (some authors use $\alpha$ rather than $\gamma$). This value of the exponent (or slope in log-log space) is the threshold where small events (like nanoflares) contribute as much as large events to the overall energy budget. A power-law index $\gamma > 2$ (e.g., $\gamma = 2.5$) implies that small events dominate the total energy release, whereas $\gamma < 2$ (e.g., $\gamma = 1.5$) indicates that the energy budget is dominated by large events. See \cite{Hannah2011} for a survey X-ray of observations demonstrating that $\gamma$ is close to 2 for a large range of flare event energies. 
    
    However, at lower energies, the topographic analysis breaks down. Events become sufficiently numerous that, in the absence of a hard cutoff of the energy distribution, pixels in the observations are more likely to contain multiple heating events rather than a single one. Therefore, it's not possible to detect a burst of heating based on whether it shows a spatially and temporally distinct increase in emission. It may instead be due to a chance overlap of multiple heating events. In the absence of clear spatial and temporal isolation, there is no one-to-one correspondence between a heating event and an emission signature --- we cannot say, simply put, that a single brightening must be the result of a single heating event\footnote{There is also the fact that the response of a channel to heating may initially be a dimming, if material is heated out of the temperature passband, followed later by a brightening.}. In this paper, we present a resolution of this problem by end-to-end simulation of the process leading from the injection of heat in a coronal volume to the algorithmic detection and categorization of a brightening event.  We now detail this methodology.

\section{Methodology}

    Despite the breakdown of the `topographic analysis,' a distribution of detectable brightening events can be determined by the distribution of heating events, provided that the detectable phenomena are treated as a category of event distinct from the heating itself. For example, a very high frequency of heating events will produce a confusion limit  (i.e., there is not one but many heating events affecting most lines of sight at any given time) such that the observed emission is almost continuous -- the detected events (e.g., excess photon counts over some time window) will be both small and few, and due to chance fluctuation in size and number of a large quantity of underlying heatings (a la large-$n$ Poisson noise). If the heating events are infrequent (and correspondingly high in energy), on the other hand, we return to the individually identifiable event distribution mentioned above. In this paper, we refer to the heating events as the `{\em underlying} events' and a set of resulting brightening signatures (detected by some filtering and categorization method) as `{\em detected} events'. 
    
\begin{figure}
        \includegraphics[width=\textwidth]{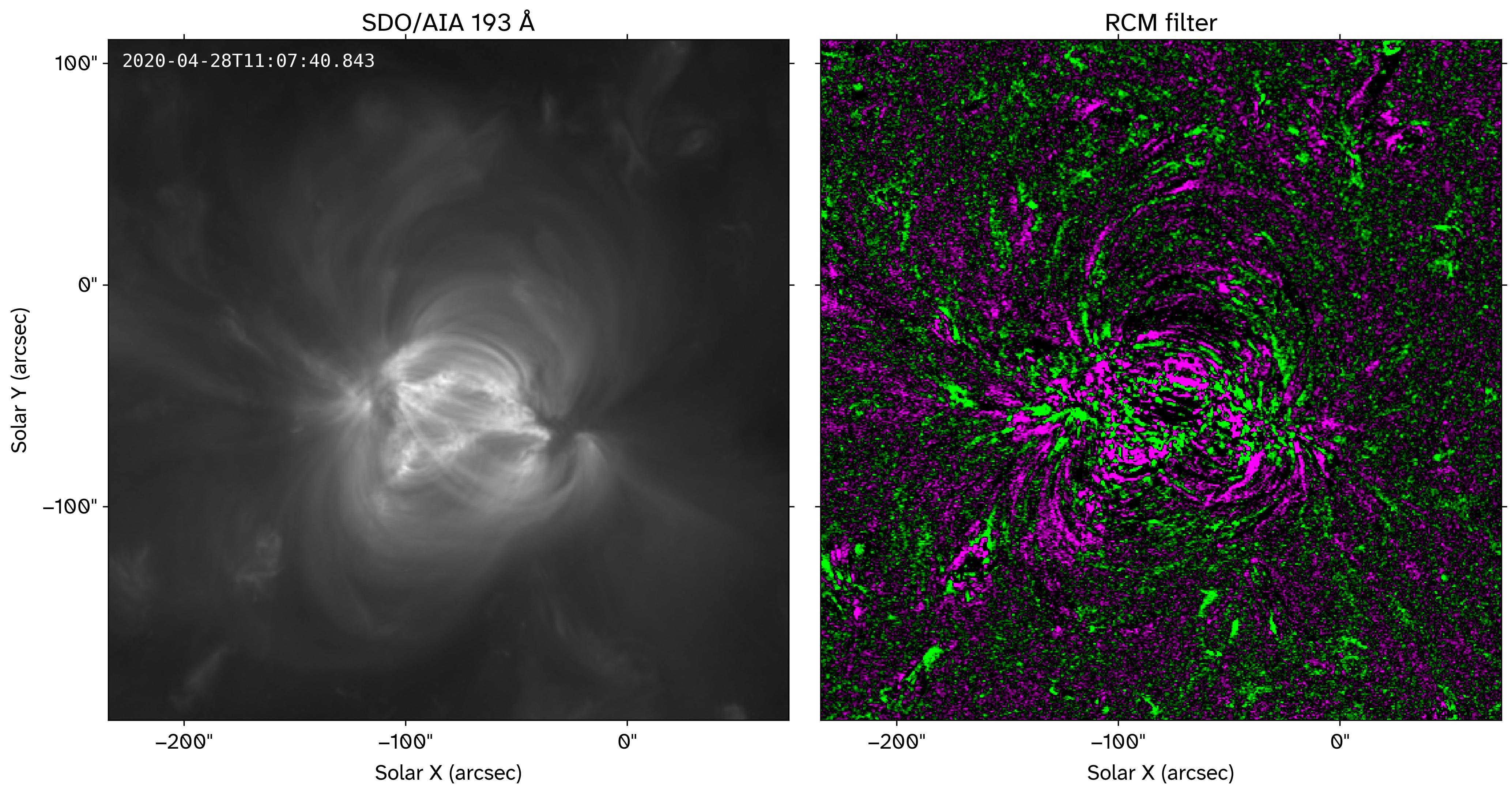}
        \caption{Quantification of AR dynamics. EUV image sequences such as this one from SDO can appear fairly static on timescales of minutes (left), but when processed using the RCM method \citep{PlowmanRCM2016} they show widespread variability at those timescales (right: green or purple pixels have a statistically significant brightening or dimming, respectively), which could be evidence for nanoflares. This figure shows a single frame from a movie available in the supplemental materials.}\label{fig:aia_variability}
    \end{figure}

    With the large-event scenario eliminated for purposes of understanding the `ordinary' (i.e., outside of significant flare events) nature of active region heating, we can only discover the properties of the underlying events by understanding those of the detected events. This inference approach is motivated by the now well-established discovery that there is widespread variability in coronal emission, not the near-continuous emission predicted by the very high frequency scenario. The recent discussion of `campfires' in Solar Orbiter EUI \citep{EUI_campfires} observations is one such example. The original impetus for this research is finding widespread variability that resembles nanoflares using the method of \cite{PlowmanRCM2016} (see Figure \ref{fig:aia_variability}). However, such detections do not by themselves determine if the underlying event processes are nanoflares. A way of connecting the underlying events to the observed events was still necessary, which is the focus of this research.

    The approach of the current work is to simulate the process that leads from underlying to detected events with enough fidelity to capture the effects at play --- confusion limits and overlap of active region structures, the difference between heating and the response of an emission passband, instrument resolution and noise, and the biases of detected event filtering and categorization methods themselves. Different filtering and categorization methods, for example, will produce differing detected event distributions for the same input observations.
    
    To accomplish this task, we create a model of a real active region structure, infer its spatial heating distribution, inject heating events according to a given frequency distribution, simulate the response of the structure to the heating, forward model the emission, and process to produce synthetic detected events. The observed active region is also processed to produce real detected events. Critically, this processing is accomplished using the same method for both observed and synthetic images. 
    Data are taken from the Atmospheric Imaging Assembly \citep[AIA;][]{aia_paper} and the Helioseismic and Magnetic Imager \citep[HMI;][]{hmi_paper} onboard the Solar Dynamics Observatory \citep[SDO;][]{sdo_paper}.

    \subsection{Event Detection and Categorization}\label{sec:event_detection}

        While topographic analysis cannot directly constrain the properties of underlying heating events, it nonetheless provides a useful characterization of the observable signatures they produce. Our event detection methodology is therefore a relatively straightforward take on a topographic analysis. We first identify pixels in an image sequence (correcting for solar rotation) that have statistically significant (as defined by the well-characterized AIA read and shot noises) brightenings as measured by the difference between a per pixel running median (i.e., along the time axis of the image sequence) and each pixel's value at the center time of the running median window. This is the RCM method \citep{PlowmanRCM2016}. The result is a Boolean data cube that labels whether each coordinate in the cube has an above-threshold brightening. We then label each contiguous (spatially and temporally) region of the cube that is above threshold as a discrete event. From there, we use the following properties of these labeled events as the detected parameters of record:
        \begin{itemize}
            \item the amount of excess flux (above the running median, as determined by the RCM method) summed over the space and time area of the event;
            \item the duration of time where the event is above the threshold; and
            \item the maximum area of the event above threshold.
        \end{itemize}

        These are directly related to the observable quantities of a solar region (i.e., counts in pixels). These observable properties are \emph{not} directly related to those of the underlying heating events, which, as noted above, cannot be inferred at nanoflare energies due to source confusion and the indirect relationship between energy deposition and coronal emission. To establish such a relationship, we must simulate the processes of heating, emission, and source confusion, which ultimately link underlying events to our given set of detected event parameters. We describe our simulation process next.

    \subsection{Simulation and synthesis}\label{sec:simulation}

\begin{figure}
            \includegraphics[width=\textwidth]{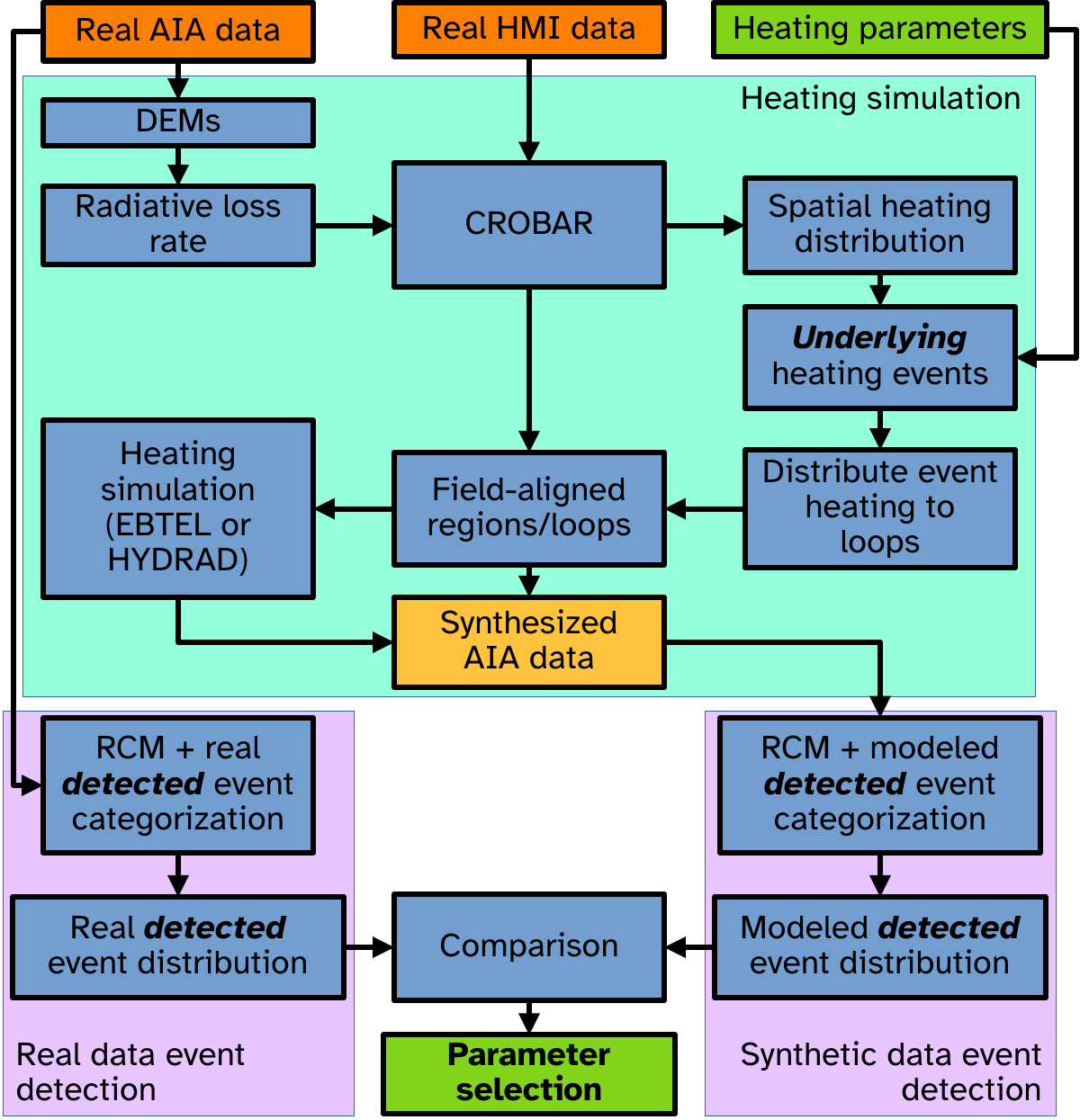}
            \caption{Diagram of the analysis methodology; see description in Section~\ref{sec:simulation}.}\label{fig:boxology}
        \end{figure}

        Here we describe the `end-to-end' analysis method. As referenced in the Introduction, the analysis is built around creating a facsimile of a real active region in which we inject heating events with a specified heating distribution, simulate the heating, synthesize data, and generate the distribution of synthetic detected events in the same way as we do with the real data. This methodology ensures that the indirect means by which the {\em underlying} events give rise to the {\em detected} events are captured, despite the relatively unsophisticated nature of the detection process. Figure~\ref{fig:boxology} provides a graphical description of the elements of the analysis and their flow.

        The analysis begins with a set of data --- a sequence of AIA images and an HMI magnetogram from near the center of the observing interval. We use a one-day sequence of NOAA active region 12760 on 2020 April 28, which has also been studied recently in \cite{Kucera_GX2026} and is the target region of the S2-06 (Origins of the Spectral Irradiance and its Intermediate Timescale Variability) International Space Weather Action Team (ISWAT). The analysis includes a CROBAR \citep[][see Section~\ref{sec:cbar} for details]{plowman2026} 3D reconstruction of the spatial heating distribution of the active region. Additional input is the spatial resolution of the simulation and a set of heating parameters, the power-law exponent of the heating event energy distribution, the high- and low-energy cutoffs of the power law, and the spatial size of heating events. The parameters are summarized in Table~\ref{tab:sim_parameters}.
    
        From the AIA data, we first compute a set of differential emission measures (DEMs) averaged over a fiducial time interval within the data set from 09:15 to 13:15~UTC with 5-minute cadence. From the DEMs, we then compute the radiative loss rate for the region. The event detection process described in Section~\ref{sec:event_detection} is also applied to this entire 24-hour data set. However, due to pointing errors, we omit the times between 19:55:05 and 22:33:28~UTC.

        \begin{table}[h!]
            \caption{Summary of simulation parameters.}\label{tab:sim_parameters}
            \begin{tabular}{c c p{0.475\textwidth}}
                Parameter & Value(s) & Description\\
                \hline
                $\gamma$ & 1.8, 2.2, 2.8 & Number distribution of heating events versus energy according to $n\,dE \propto E^\gamma$. \\
                \hline
                $E_\mathrm{min}$ & $2\times 10^{22}$~erg & Minimum energy cutoff of power law. \\
                \hline
                $E_\mathrm{max}$ & $1\times 10^{26}$~erg & Maximum energy cutoff of power law. \\
                \hline
                $\Delta x$ & 140~km & Voxel size setting fundamental simulation resolution. Fieldlines spacing must be at least this large at footpoints, larger as they expand upwards. \\
                \hline
                $\Delta T_h$ & 200~s & Duration of heating events.\\
                \hline
                $\Delta x_h$ & 700~km & Size of heating events (scaled with $\Delta x$). \\
                \hline
                $E_\mathrm{tot}$ & $\sim 1.24\times 10^{29}$~erg & Total heat energy input (varies slightly between runs). \\
                \hline
                $\alpha$ & 3~Gm$^{-1}$ & Linear Force-Free Field current scaling parameter (tuned with residuals from CROBAR reconstruction). \\
                \hline
                $h_\mathrm{scal}$ & 54~Mm & Scale height of 3D reconstruction, corresponds to a typical temperature of 0.9~MK. \\     
            \end{tabular}
        \end{table}

        \subsubsection{CROBAR Reconstruction of Active Region 12760}\label{sec:cbar}

\begin{figure}
            \includegraphics[width=\textwidth]{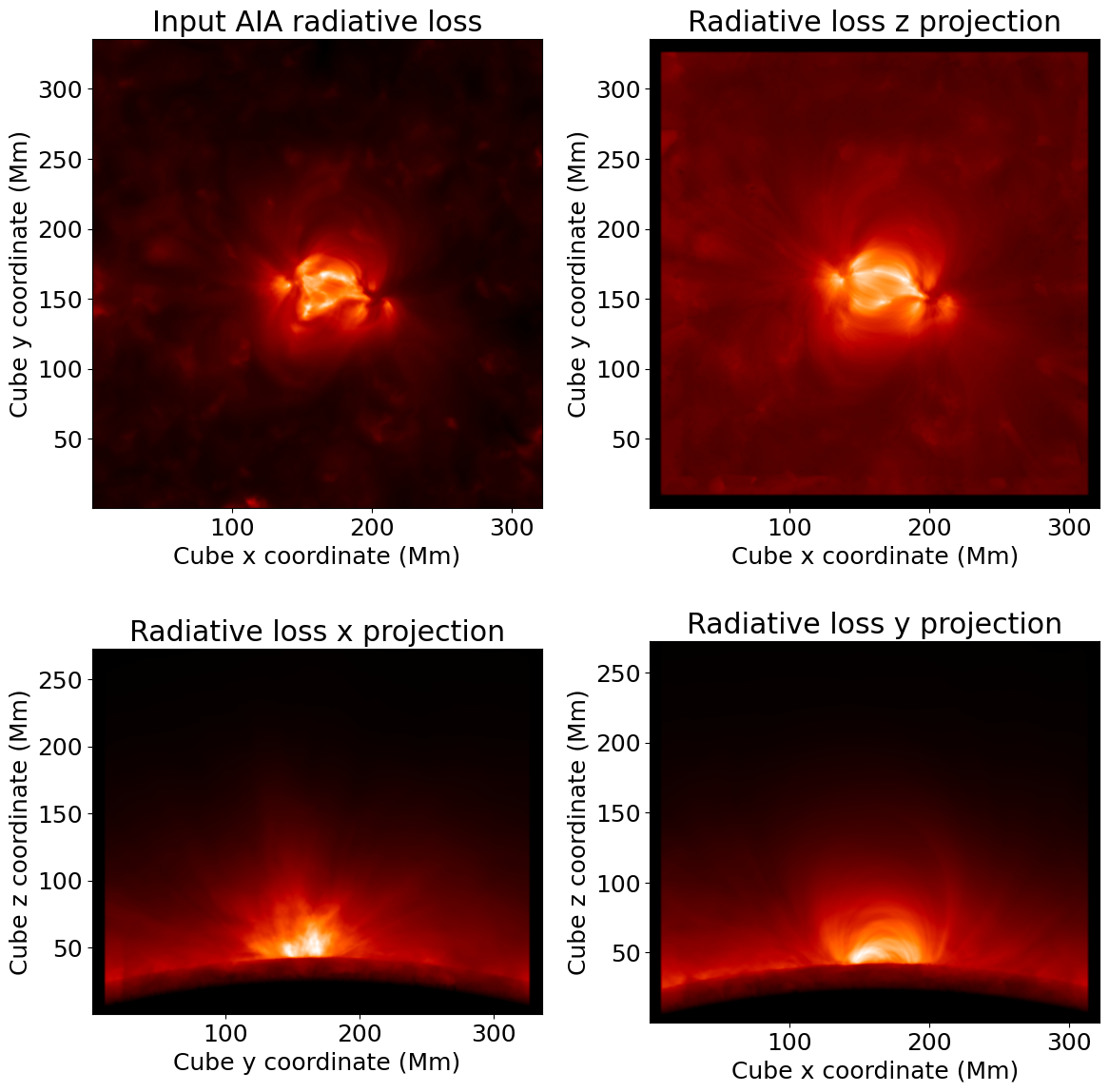}
            \caption{Reconstruction of the radiative loss rate with CROBAR for NOAA AR 12760 on 2020 April 28. The top left and right panels show the input radiative loss rate estimate and the reconstruction projected along the $z$ (vertical) axis, respectively.
            The lower left and right panels show the projection onto the $x$ (longitude-aligned) axis and $y$ (latitude-aligned) axis, respectively. These radiative loss rates are used as estimates for the heating rate injected into our simulation.}\label{fig:radloss}
        \end{figure}

        To produce synthetic AIA images, we use the CROBAR reconstruction method as described in \cite{plowman2026}. CROBAR requires two inputs: a base magnetogram, for which we use HMI data to perform a linear force-free field \citep[LFFF][]{WiegelmannSakurai_FFF2021} extrapolation, and an emission input, for which we supply the radiative loss rate image. Together, these allow CROBAR to estimate the 3D radiative loss rate for the region, from which synthetic AIA images are produced. This reconstruction fits a radiative loss rate that is constant along each field line except for a scale height of 54~Mm (i.e., the radiative loss rate is proportional to $e^{-z/z_0}$ where $z_0=54$~Mm), for which we optimize the LFFF $\alpha$ \citep[this is quantifies the amount of twist in the magnetic field and can be roughly thought of as a number of revolutions per unit length; the field becomes unstable when the number of turns exceeds 1; see again][]{WiegelmannSakurai_FFF2021} based on the CROBAR residuals \citep[again as described in][]{plowman2026}. We found the best-fitting $\alpha$ to be 3~Gm$^{-1}$, a low value for an active region of this size suggesting a low rate of magnetic energy injection. The radiative loss rate and its 3D reconstruction are shown in Figure~\ref{fig:radloss}.

        This 3D radiative loss rate is ultimately used as a proxy for the 3D spatial distribution of the heating events. Combining this with the event heating distribution parameters described in Table \ref{tab:sim_parameters}, these combined inputs generate a realization of the underlying heating events (position, time, energy, size, and duration) covering the entire observing interval. 

        One of the outputs of CROBAR, in addition to the 3D radiative loss rate, is a set of volume-filling field-aligned regions that group every point in the volume by association with its nearest field line. With this mapping, we distribute every heating event back onto the field-aligned region whose size and position place it within. Generating such realizations was the original purpose of the codebase that ultimately became CROBAR, which was itself based on an early version of the synthesizAR framework \citep{barnes_synthesizar}, modified to make field lines volume-filling and spatially addressable.

        \subsubsection{Hydrodynamic Simulation and Visualization}

        The above framework creates a set of field-aligned regions, complete with their geometry (height, size, length, area, expansion, and so on) and the net profile of heating entering the region (quantity and time). This setup is sufficient input to simulate with the current crop of fieldline hydrodynamic simulators, such as the Enthalpy-Based Thermal Evolution of Loops model \citep[EBTEL; ][]{EBTEL_latest}, which is the source of our primary results. In addition, simulations were performed using the 1D field-aligned HYDRAD loop code \citep{HYDRAD_TRAC}, further discussed in Section~\ref{sec:tne}. EBTEL is fieldline-averaged and a benchmark for this class of simulation but cannot show processes which require resolving the field-aligned coordinate; HYDRAD can do this but is far ($\sim$10$^6$~times) slower. We use EBTEL because its slow speed which makes it impractical to use for studies requiring simulation an entire active region's worth of field-aligned regions (we document our efforts along those lines in Section \ref{sec:tne}). These solvers determine the impact of the injected heating on the coronal region and the time-evolving properties of the region, most importantly its temperature and density as functions of time.

        EBTEL's {\em fieldline-averaged} properties mean that it returns an averaged value of temperature and density across a given coronal loop, rather than computing the basis state as a function of length along the loop. However, given that synthetic image production requires spatially resolved emission along the line of sight, it is imperative to produce emission profiles that include the dependence of emission on length. To accomplish this spatial reconstruction, we estimate a length dependence on temperature based on analytic loop profiles. Specifically, \cite{Martens2010} finds that the temperature profile of a loop is not strongly dependent on its heating and that the temperature is roughly given by
        \begin{equation}
            T(l) = T_\mathrm{apex}\big[(1-l/L)l/L]]^{1/3},
        \end{equation}
        where $T_\mathrm{apex}$ is the apex temperature, $l$ is the arc length along the region, and $L$ is the full length of the loop/region. This parameterization is an approximation of the more general form that depends on heating that is in terms of $\beta$ functions. Furthermore, we have found that this heating dependence of the temperature profile can be further approximated by changing the exponent in front from $1/3$ to a general exponent $\eta$:
        \begin{equation}
            T(l) = T_\mathrm{apex}\big[(1-l/L)l/L]]^\eta.
        \end{equation}
        
        To produce length-dependent temperature and profiles based on these, we set $T_\mathrm{apex}$ equal to the EBTEL apex temperature, the pressures (with exponential scale height based on the temperature) of this profile so that the total energy matches between this and the EBTEL simulation, and adjust $\eta$ to ensure the radiative loss rate matches that of the EBTEL simulation. Thus, the energy budgets become approximately consistent.

       Each field-aligned region is now characterized by temperature and density profiles as functions of loop coordinate and height. To convert these back into a 3D volume, we then use the same volumetric field-aligned region matching produced by CROBAR, where every point in the volume is identified with a field line and has a well-defined height and arc length. This identification method allows us, for each voxel, to look up which field line it is on and its arc length, assigning to it the temperature and density of that field line at that length. From there, we calculate the emission of the voxels as they would be observed by AIA and project the resulting emission cube down onto the AIA field of view. The corresponding count rates are then computed and combined with an estimated measurement noise (read and shot) accordingly, producing our analogue of the real AIA image. This process is repeated for every point in time in the 24-hour simulation, at the same 12-second cadence as in the AIA data.

        This reconstruction ultimately produces a set of synthetic data that can be processed in the same way as the AIA data cube (omitting solar rotation correction) to find a detected event distribution corresponding to our input event distribution. In terms of computational time, the entire process can be done on desktop computer hardware in real time or better (i.e., 1~hour of simulated time takes no more than 1~hour of computer time).
        
\section{Details of results}\label{sec:results}
    We perform this simulation with three different choices of the underlying event exponent: $\gamma=1.8$ (slightly large-event weighted, lower frequency), $\gamma=2.2$ (slightly small-event weighted, medium frequency), and $\gamma=2.8$ (small-event dominated, high frequency or near continuous). 

\begin{figure}
        \includegraphics[width=\textwidth]{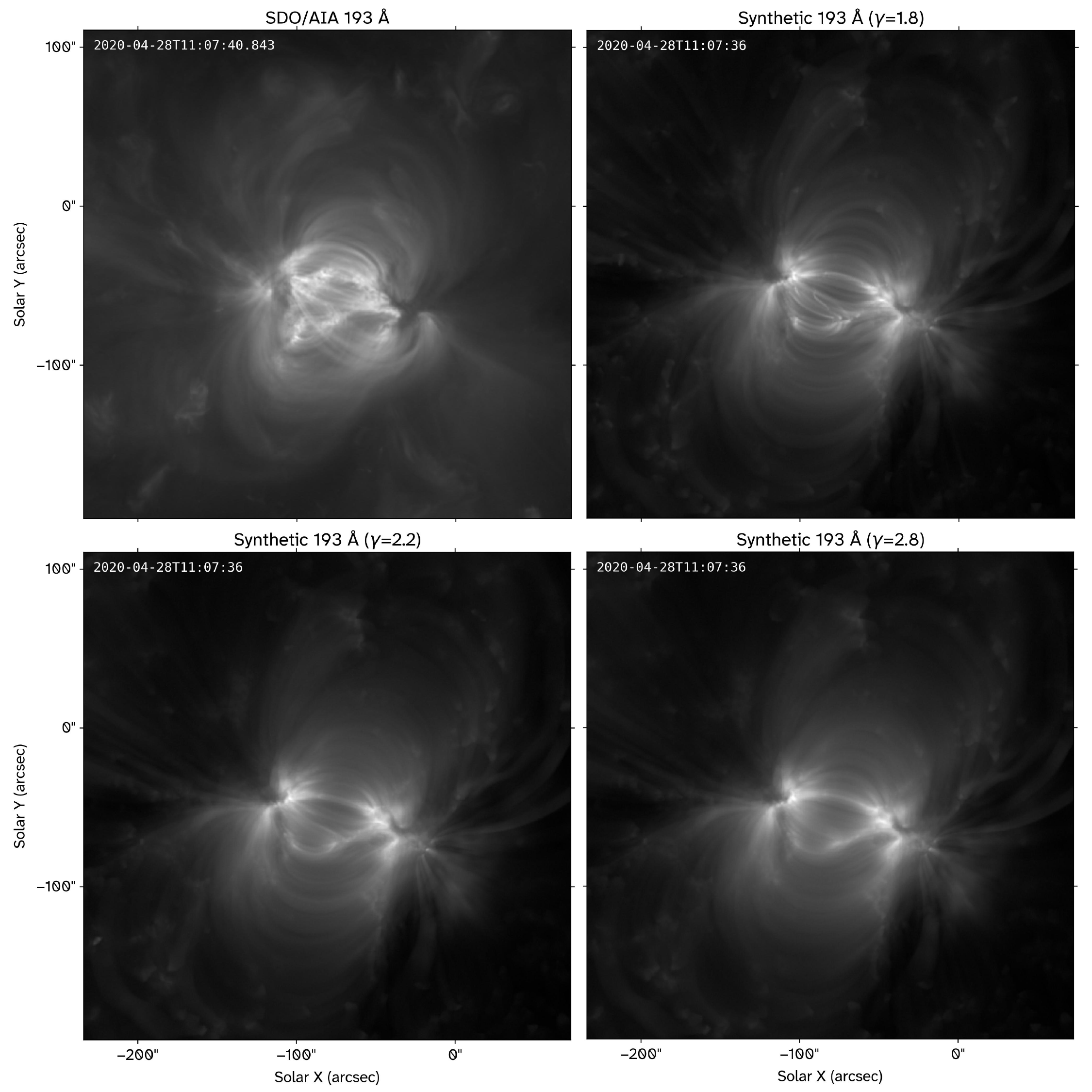}
        \caption{Comparison of intensities between real AIA data (top left) and our simulations -- large-event biased ($\gamma=1.8$) at top right, small-to-medium-event biased ($\gamma=2.2$) at lower left, and smallest/continuum biased ($\gamma=2.8$) at lower right. While intensities in the simulations are very similar to each other and comparable to the observations, the RCM processing (Figure~\ref{fig:aia193_rcms} shows that small-event-dominated heating scenarios are not consistent with the data.}\label{fig:aia193_intens}
    \end{figure}

\begin{figure}
        \includegraphics[width=\textwidth]{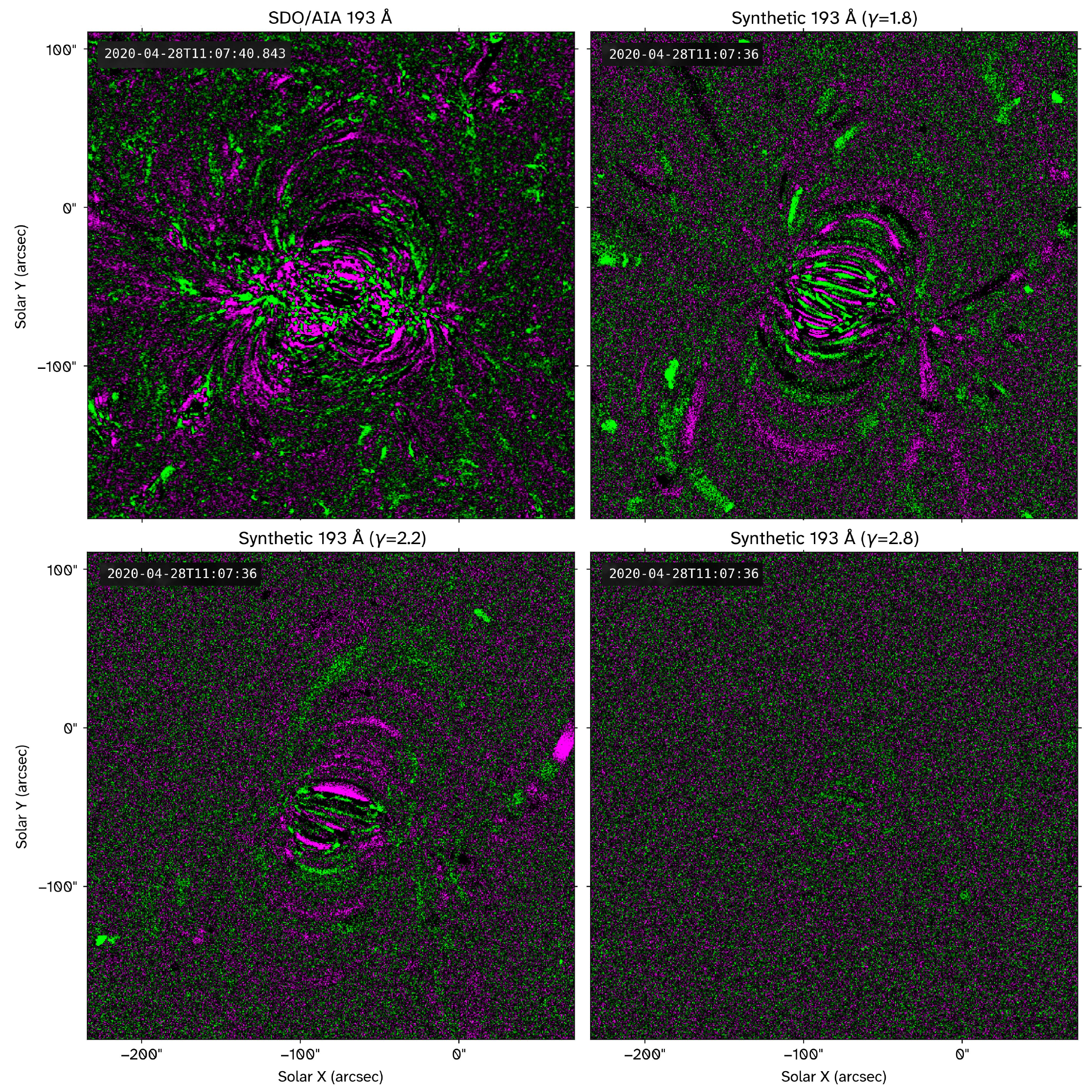}
        \caption{Comparison of RCM processed frames between real AIA data (top left) and our simulations -- large-event biased ($\gamma=1.8$) at top right, small-to-medium-event biased ($\gamma=2.2$) at lower left, and smallest/continuum biased ($\gamma=2.8$) at lower right. The RCM processing shows that small-event-dominated heating scenarios are not consistent with the data, even though the intensities (Figure~\ref{fig:aia193_intens}) are very similar to each other.}\label{fig:aia193_rcms}
    \end{figure}

    The 3D spatial heating distribution cube is shown in Figure~\ref{fig:radloss}. Similarly, a corresponding real AIA 193~{\AA} image and an RCM processed frame are shown in Figure~\ref{fig:aia_variability}. Intensities (Figure~\ref{fig:aia193_intens}) and RCM processed frame examples (Figure~\ref{fig:aia193_rcms}) are illustrated for each of the simulated gammas, along with the example real AIA 193~{\AA} frame. Movies for each of the runs and the real data are available in the supplemental materials.

    Following the RCM analysis, it can be seen that $\gamma=2.8$ does not produce anywhere the same level of RCM-filtered variability as the real solution, even though the non-processed intensity levels in AIA 193~{\AA} are comparable. This discrepancy implies that the level of heating is correct, but the heating events are individually too small and numerous, leading to a near-continuous heating distribution. 

    At higher frequency heating, $\gamma=2.2$ produces a much more substantial level of RCM-filtered variability, although it is still too low to be consistent with the real AIA data, suggesting that this heating exponent is still too weighted toward small events to produce the observed variability.

    Finally, $\gamma=1.8$ produces a similar level of RCM-filtered variability, although the events also look somewhat blockier than the real data. This result suggests that the $\gamma=1.8$ simulation most closely reproduces the observed AIA data, with the best agreement found in the AR core, though the match remains imperfect.

\begin{figure}
        \includegraphics[width=\textwidth]{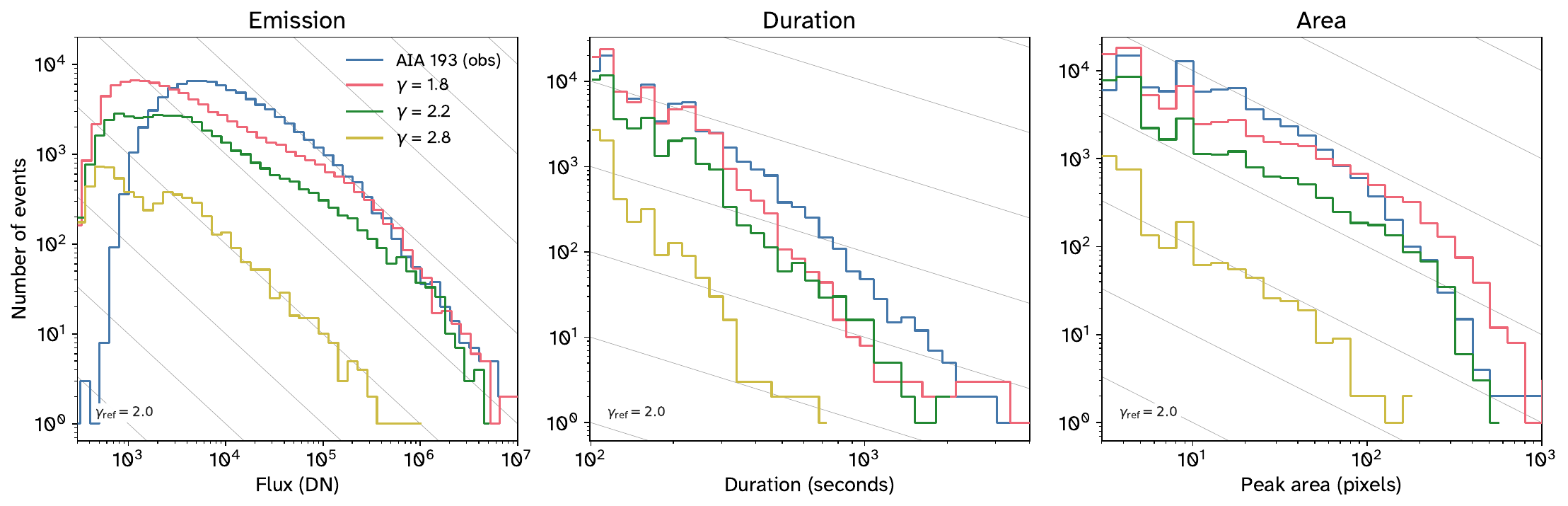}
        \caption{Histograms of detected event parameters for real and synthetic data -- excess emission quantity (left), duration (left), and area (right).}\label{fig:event_histograms}
    \end{figure}

    A more quantitative comparison is provided by Figure~\ref{fig:event_histograms}, which shows the distribution of the excess emission, size, and duration of the detected events compared with the real data, in the form of histograms. We find that the observational excess emission is most similar to the $\gamma=1.8$ model, while for the observed area the $\gamma=2.2$ model is more similar for larger/longer detected events. For $\gamma=1.8$, it is more similar for smaller/shorter events. Based on these histograms, it would appear that the best fitting value of $\gamma$ is bracketed between $1.8$ and $2.2$, supporting the hypothesis of a continuous distribution of impulsive heating events having a significant contribution to the heating of the corona. 

    Although $\gamma=1.8$ appears to fit best overall, especially in relation to the synthesized 193~{\AA} emission flux, it has an overabundance of larger heating events. This offset could suggest that the optimal value lies near $\gamma=2.0$, intermediate between the two cases, though this remains to be tested explicitly. However, the resolution of the simulation can also have an impact on the results. A voxel grid size of 140~km (0.14~Mm, or roughly one quarter of AIA's pixel size) was used, due to memory limitations on the desktop class computers where the work was carried out. Earlier runs performed with a lower resolution produced a poor fit to the observed AR --- the events were much too large and monolithic at that resolution using $\gamma=1.8$, and $\gamma=2.2$ appeared to be a better match. It is therefore likely that an even higher resolution would somewhat reduce the excess of large events in the simulation, but the extent of which remains to be investigated, as it is not currently feasible in the present work due to time and hardware constraints. 

    In both $\gamma=1.8$ and $\gamma=2.2$ runs, the simulated detected events were shorter in duration than the real events. Barring differences in the hydrodynamics, the most interesting potential explanation (bearing mind that there is not a 1-to-1 correspondence between the parameters of underlying events and those of detected events) is that the real solar heating events are longer-lasting than our simulated events. For simplicity, we used a fixed duration of 200~seconds for all events. Either the solar heating events are longer in duration, at least for large events, or the solar events are more clustered than ours, leading to temporal overlap (our events are fully uncorrelated). If the latter, it would argue against the idea of there being some sort of recharge time between heating events, since that would lead to less overlap rather than more.

\begin{figure}
        \includegraphics[width=\textwidth]{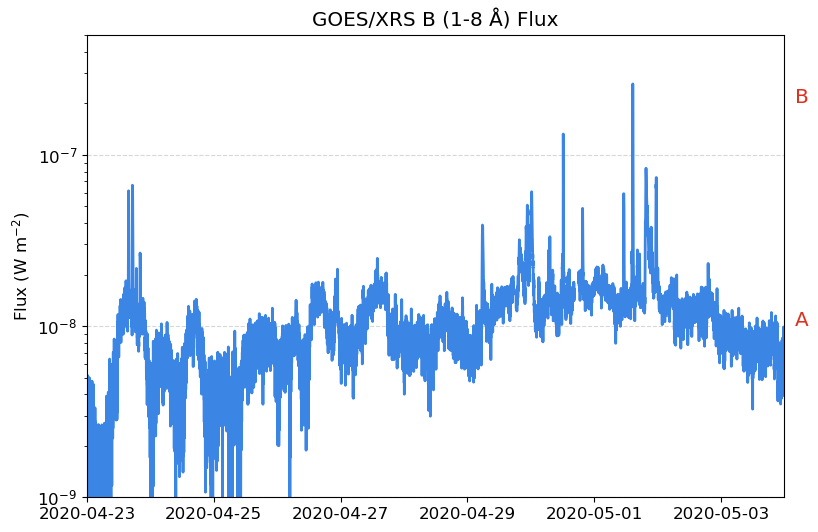}
        \caption{GOES fluxes while NOAA AR 12760 was on disk. The simulated period was based on data from 28 April 2020. The sun was very quiet during this period, with the AR being the only one of note on disk.}\label{fig:goesflux}
    \end{figure}

    An additional constraint on the impulsive event energy spectrum is the distribution of conventional, detectable flares arising from the region. If both the high-energy and low-energy events obey the same power-law spectrum, which is the hypothesis that this paper aims to understand and relate to the real Sun, then that power law must also be consistent with the number of larger flares experienced by the region. This number is quite small --- over the entire 12-day period (23 April to 5 May 2020) where it is on-disk for the rotation in question, there were only two events which rise above A-class (the lowest on the GOES scale), and those only modestly reached into B-class. The rest of the Sun was even quieter, with the region in question being the only one of note on disk. We verified that the region shows flare-like signatures in AIA 94~{\AA} at the time of the GOES B-class fluxes. See Figure~\ref{fig:goesflux} to see the GOES flux for this period.

\begin{figure}
        \includegraphics[width=0.499\textwidth]{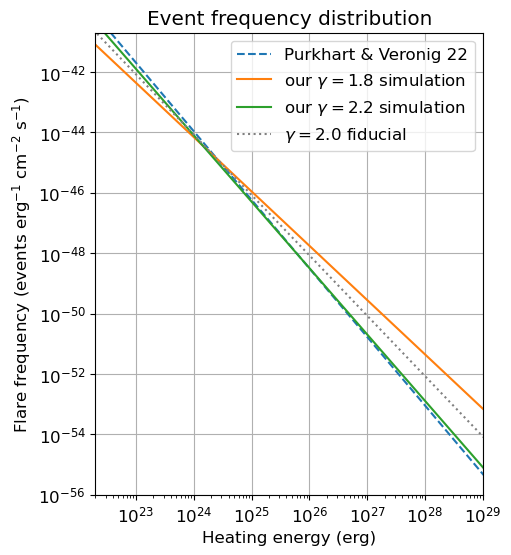}
        \includegraphics[width=0.499\textwidth]{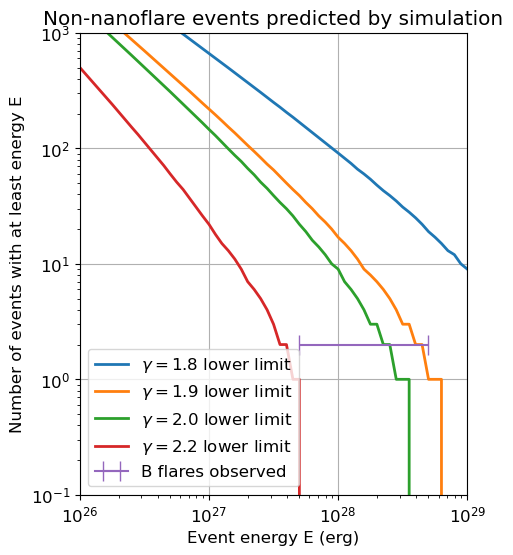}
        \caption{Flare frequencies (left) with estimate from \cite{PurkhartVeronig22} for reference. On the right, we show expected {\em minimum} numbers (99\%~confidence level) of non-nanoflares (energy over $10^{26}$~erg) predicted by various $\gamma$ based on our simulation. We have shown $\gamma=2.0$ in addition to the two we have specifically modeled in our simulation. Also shown is the region of this figure implied by the 2~small B-class flares detected while the active region was on disk, assuming that the total flare energy was between 10 and 100~times that detected in GOES 1--8~{\AA} flux. Event counts below or two the left of a given model's curve are contrary to that model, so these event counts are contrary to the $\gamma=1.8$.}\label{fig:expected_flare_numbers}
    \end{figure}

    Our best-fit models with their respective $\gamma$ and overall energy each make predictions about how many larger events should be present, and $\gamma=1.8$ in particular predicts of order 100~such events, far more than $\gamma=2.2$ (or indeed $\gamma=2.0$) would. We show predictions for these three $\gamma$, and our overall input energy for low energy events, in Figure~\ref{fig:expected_flare_numbers}. The figure also shows count rates based on the two detected B~flares, with error bars based on the (considerable) uncertainty in converting GOES-passband energy for these events (which is roughly $5\times 10^{26}$~erg) into an overall event energy. These small flare counts are consistent with $\gamma$ lower than 2.2 and perhaps as low as 1.95, but not consistent with $\gamma=1.8$. Figure~\ref{fig:expected_flare_numbers} also shows the total flare frequency distribution alongside a DEM-based quiet-Sun estimate from \cite{PurkhartVeronig22}. Their estimate has a $\gamma$ slightly higher than our $\gamma=2.2$, which we found was too biased toward small events to match the real data in RCM-filtered variability. Otherwise, their power law is very similar. No attempt was made in our simulation to match the \cite{PurkhartVeronig22} result, instead our overall energy input was tuned so that the emission of the simulation matched the real AIA data.

    The foregoing analysis assumes a single power law for the heating event energy distribution. If the energy distribution is instead not a single power law, there are two broad possibilities which can be thought of on average as analogous to a piecewise two-component power law:
    \begin{itemize}
        \item Steeper power-law slope (on average), larger $\gamma$, for low-energy events, and shallower slope, smaller $\gamma$, for high-energy events
        \item Shallower power-law slope, smaller $\gamma$, for low-energy events and steeper slope, larger $\gamma$, for high-energy events
    \end{itemize}
    
    Of these two, the first will lead to more high-energy, large-area events than a single power law, as well as more very low-energy, effectively continuous events (in terms of their emission). The net effect is that it will perform worse by both metrics relative to the real data than a single power law.

    The second possibility leads to fewer of the high-energy, large-area events that appear to match the observations poorly, while not having as much of the static component that appears to make the $\gamma > 2$ (e.g., 2.2) a poorer match to the data. That is, it would appear to be an easier fit to the observations than the single power law. This possibility also concentrates more of the energy distribution in the intermediate energy range around $10^{24}$~erg, placing a larger fraction of the heating in the nanoflare regime rather than at the extremes.

    In conclusion, then, the simulation results in conjunction with the small number of B-class flares observed require $\gamma$ to be smaller than~2.2 but no less than about~1.95. An energy spectrum that is not a single power law would make for an easier fit but has more parameters and may tend to bias the outcome in favor of the nanoflare hypothesis. Therefore, we refrain from invoking it as the preferred explanation until it has been proven to be strictly necessary. An investigative run with a non-power-law energy distribution is planned for future research.
            
\section{Dynamics and Thermal Non-Equilibrium}\label{sec:tne}
    
    Another facet of this work is potential differences between the field-averaged EBTEL simulations and more sophisticated 1D simulations, such as HYDRAD, which resolve the field-aligned coordinate. Of particular interest is the idea of `Thermal Non-Equilibrium' \citep[TNE; e.g.,][]{TNE_Froment18, TNE_Johnston2019}, where a constant heat input can produce oscillating quadi-periodic cycles of heating and condensation. To capture this behavior, we have attempted to replicate our EBTEL runs with the HYDRAD \citep{HYDRAD_TRAC} field-aligned hydrodynamic code. TNE is most likely to happen with heating concentrated near the footpoints of the field-aligned regions, so these runs have a constant heating equal to the average for each region in our EBTEL simulation, at a height of 5.5~Mm above the photosphere with a symmetric (Gaussian) scale height of 2.0~Mm. The heating was distributed proportionally to the area on either side of the field-aligned regions, and to investigate the effects of TNE as an alternative to impulsive heating, the heat input was constant in time.

    To perform the full analysis with HYDRAD, most (over 90\%) of the total heating injected in the simulation must be modeled with HYDRAD. This is captured by roughly 1500~of the $\sim$8000 field-aligned regions in the simulation volume, and we set out to run HYDRAD on those~1500. However, after roughly 10~CPU core-years of execution time, only 250~of these field-aligned regions were successfully simulated with HYDRAD. Of the rest, HYDRAD either crashed, the simulation failed to converge, or timed out after a maximum of 1~week of execution time per region. In addition,  roughly 50\% of the 1500~were too late in the queue to be reached in the available computation timespan. The simulation parameters were adjusted from their defaults, changing the maximum grid refinement level from 12 to 13 and the maximum cell width to either 200~km or 0.5\% of the field line length, whichever is smaller, down from 0.5~Mm to achieve better fidelity. Transition region broadening was also implemented, as mentioned in \cite{HYDRAD_TRAC}, for a few example field lines, but saw no significant change in the results.

\begin{figure}
        \includegraphics[width=\textwidth]{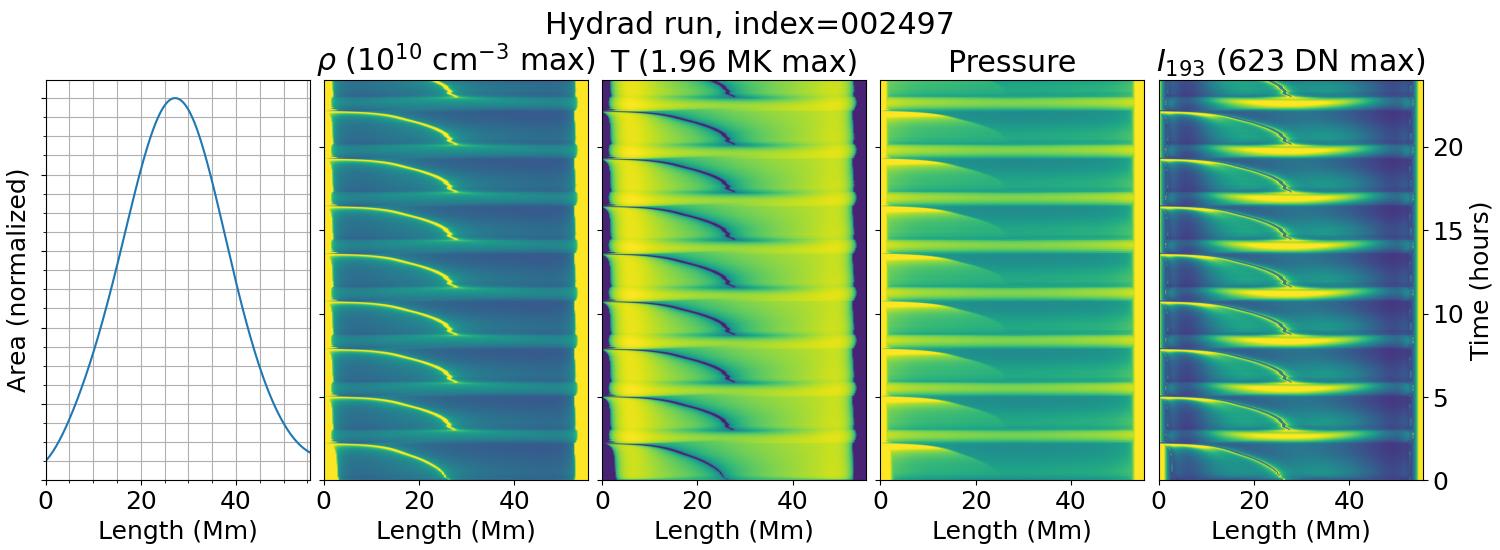}
        \includegraphics[width=\textwidth]{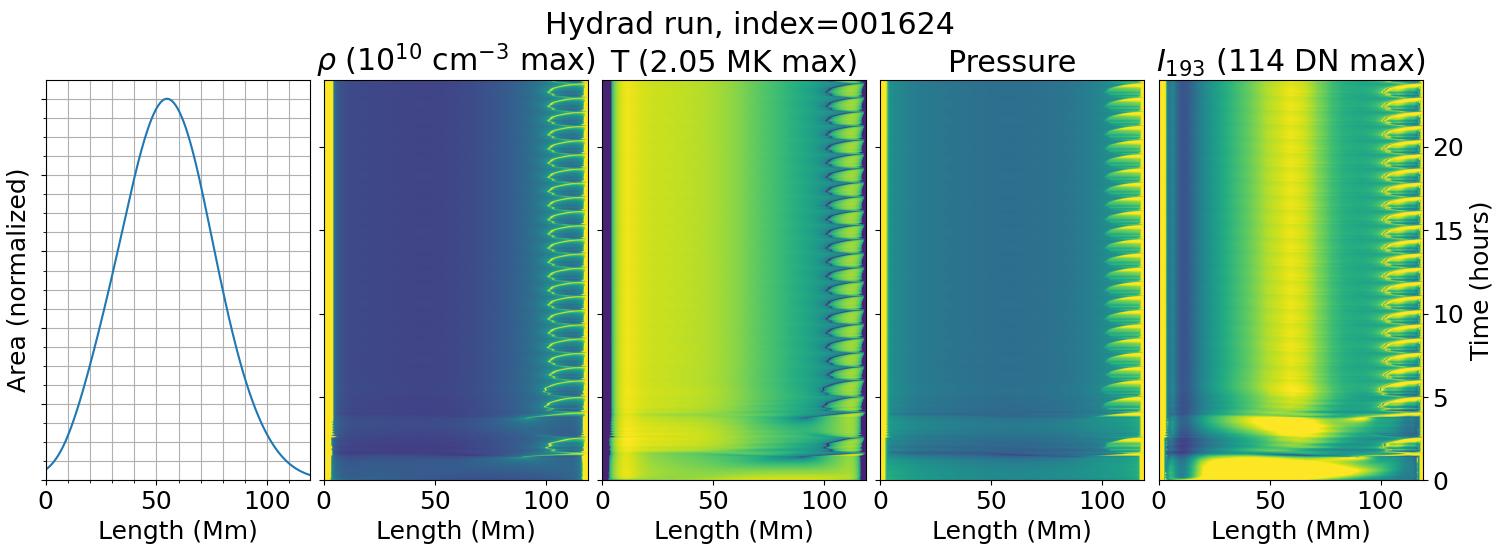}
        \includegraphics[width=\textwidth]{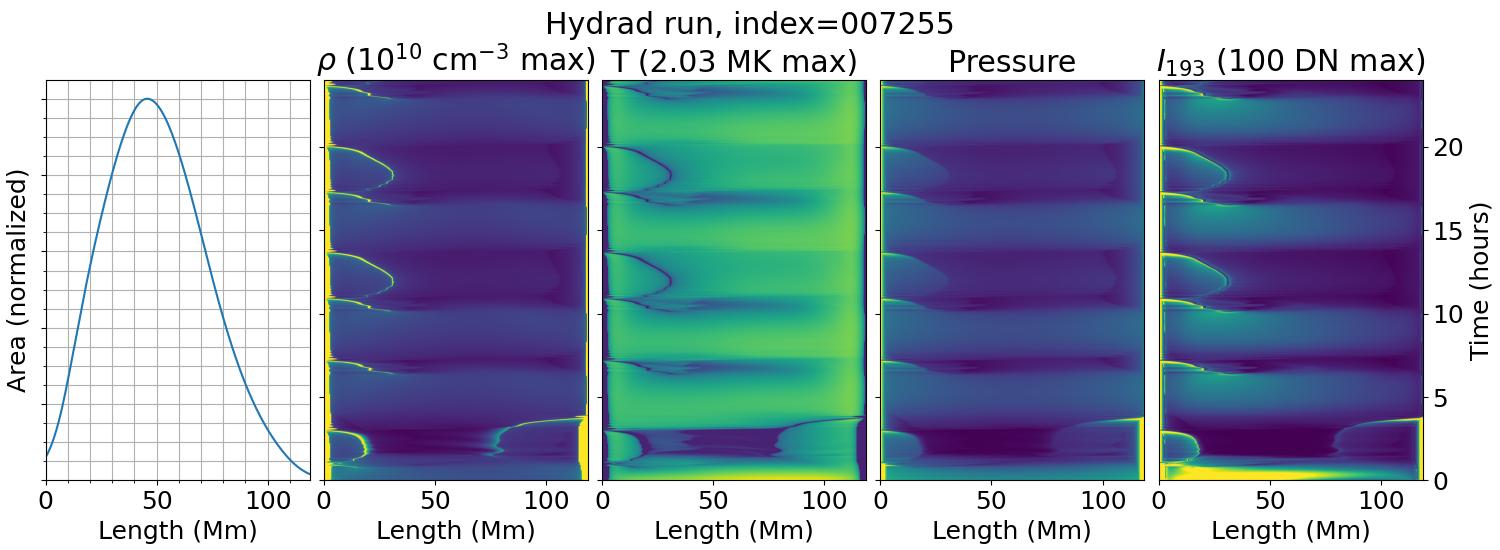}
        \caption{Examples of the classes of results from the constant heating HYDRAD simulations. Most common is a full condensation (top), where the entire atmosphere largely drains into the photosphere before being replenished. Less common (middle) is a coronal `bloop' where the condensation first rises, then descends back into the photosphere, often remaining more localized and not affecting the other leg of the region as much (if at all). A hybrid behavior, where the region oscillates between a bloop and a full condensation (bottom), is also possible. Regions with no oscillations are a small minority with this (footpoint biased) heating input, mostly occurring in very short regions or highly asymmetric ones.}\label{fig:EBTEL_examples}
    \end{figure}

    Given these computational limitations, rather than replicating the full analysis with HYDRAD, we summarize the runs that were completed. A few representative examples are shown in Figure~\ref{fig:EBTEL_examples}. Almost all regions simulated exhibited dramatic cycling in temperature, density, pressure, and AIA 193~{\AA} emission despite the constant heating input. Cycle periods are wide ranging, from minutes to hours, but the cycle-to-cycle period for a given region and heating was found to be quite stable. 

    In the typical behavior of the TNE cycle, a condensation forms on one side of the region after it has been loaded with hot material. The hot material then collapses onto the condensation, which then ballistically falls back into the photosphere. Following this depletion, the evacuated coronal volume refills due to the constant heat input, and the condensation then repeats. The temperature, density, pressure, and emission can all vary by an order of magnitude as the material collapses onto the condensation.

    A less common variation, which we have taken the liberty of calling a coronal `bloop', a condensation begins low on one footpoint, rises partway up the region, then descends again. The rest of the region can remain relatively unaffected by the condensation in this case. A mixed behavior where the region alternates between a bloop and a condensation is also possible.

    Of the small fraction of the regions that did not show a condensation or a bloop, all were either not very long compared to the heating height ($\sim$30~Mm vs. 5.5~Mm), possessed a high degree of asymmetry (though many of the asymmetric regions did show condensations), or were one of the small fraction of open regions where the simulation completed successfully.

    From this exploration, it appears that the vast majority of field-aligned regions from this sample show dramatic variation even when they receive a {\em constant} heat injection near their footpoints. Does this mean that static footpoint heating is a viable alternative to impulsive heating in explaining the observed brightness variation? We find that conclusion would at least be premature. First, due to the difficulty we experienced with the instability of HYDRAD over large simulation times, the simulation results would likely benefit from validation by additional simulation output ran with an independent loop model code.
    Second, since we have not managed to simulate enough of the regions with HYDRAD, we have been unable to construct a full 3D cube that can be used to produce and compare detected event distributions. It may be, for example, that the condensations produce a very different spectrum of durations (some of them last hours) than the impulsive simulations and the real Sun.

    The third reason, however, is perhaps the most important to consider. In these simulations, we have constantly deposited exactly the same amount of heat in the same portion of the simulation, regardless of its plasma properties. Instead, it is far more likely that coronal heating is the result of the coronal magnetic field and/or Alfv\`en waves interacting with those exact same plasma properties (temperature, density, etc). When these simulations produce dramatic brightness fluctuations, it is because they produce equally dramatic (often order-of-magnitude) fluctuations in the plasma properties as well. It is implausible to expect that they will produce no equally dramatic fluctuations in the interaction between plasma, waves, and the field that heats the corona, and therefore the coronal heating itself. So, rather than a potential explanation of steady heating, these TNE fluctuations seem more likely to be a source of variable heating as well as of variations in the plasma properties and intensities. We will continue to explore TNE-driven variability in future work.

\section{Conclusions}

    We have implemented and carried out a set of end-to-end simulations of the heating of an active region, with a full day simulated and a maximum resolution of 140~km. The synthesized AIA 193~{\AA} intensity produced appears observationally realistic. Remarkably, this includes producing apparent motion of field-aligned regions, even though the field lines in this simulation are static. We therefore conclude that similar apparent movement (e.g., `swaying') of loop-like regions in on the real Sun can also be only apparent -- due to intermittent, impulsive heating events and not actual displacement of coronal magnetic field lines.

    The initial impetus for this research was to investigate intensity fluctuations in EUV observations, which show a strong signature that could be due to nanoflare-scale heating. Our simulations therefore span a variety of nanoflare-scale heating scenarios, from large-event-dominated low-frequency heating down to nearly continuous very high frequency heating. As part of our end-to-end simulation process, we also filter and detect brightening events, applying the same event detection to the real data. We then compare the distribution of these brightening events between the real data and each of the simulations, such that the two are directly comparable.

    Comparing the simulated brightening distributions against the observations allows us to constrain the heating frequency that best reproduces the real active region. We find that the distribution of observed brightenings cannot be explained by the very high frequency (power-law index $\gamma=2.8$) heating scenario, as it has far too little brightness fluctuation despite having comparable overall brightness. 
    
    The remaining two simulated heating scenarios appear to bracket the real solar brightening distribution, with the low-frequency scenario ($\gamma=1.8$) fitting the bulk of the distribution more closely. In contrast, the medium-to-high frequency scenario ($\gamma=2.2$) fits better on the large end of the number vs. area spectrum. A comparison with the (small) number of larger-than-nanoflare events produced by this region indicates that $\gamma=1.8$ is not consistent with those observations, but is consistent with $\gamma$ between about 1.95 and~2.2. We therefore conclude that for a single power law to explain this combined analysis, the exponent must be very near~2.0. This places the majority of the event energy in the nanoflare range (roughly $2\times 10^{23}$ to $2\times 10^{25}$~erg).
    
    A non-power law event energy distribution would, of course, fit the observations better by exploring a larger parameter space. However, this scenario is only likely if it has a smaller $\gamma$ (under 2) on the low energy end of the spectrum and larger $\gamma$ (over 2) on the high-energy end of the spectrum. Otherwise, there will be an excess of large-duration events and little else. This constraint also places the majority of the event energy in the nanoflare range.

    We also investigated the effect of underlying coronal heating using HYDRAD, rather than the fieldline-averaged EBTEL model, for the hydrodynamic simulation. Here, we were unable to simulate the entire active region due to computational time and numerical stability issues. It was found that with constant heat inputs near their footpoints, these HYDRAD simulations produced dramatic oscillations in temperature, density, pressure, and intensity. These TNE-cycle fluctuations suggest themselves as a steady heating alternative to the nanoflare hypothesis. However, we argue that the dramatic oscillations in hydrodynamic properties are likely to disrupt whatever process is leading to steady heating in the first place. So, rather than enabling steady heating as an explanation for varying brightness, the oscillations render steady heating implausible in the areas where they occur. 

    We therefore conclude that TNE is a less likely explanation and that, regardless of whether the impulsive heating is a single power law, the analysis is most consistent with the majority of the energy being in the nanoflare range. For a single power law, we find that the exponent must be greater than about 1.95 but strictly less than~2.2.

    For future work, we intend to investigate additional active regions, power law indices closer to~2, and non-power law energy distributions. We also intend to continue to work toward producing full active region simulations with non-fieldline averaged codes such as HYDRAD, in order to more fully investigate TNE and other more detailed physical effects. A clean, turnkey version of our codebase is expected to be produced in time along with these efforts, but we would be happy to share it in its current state for those who would like to carry out similar simulations.

\begin{acks}
    The analysis in this work was carried out in Python, making use of NumPy \citep{numpy}, SciPy \citep{scipy}, AstroPy \citep{astropy, astropyII, astropyIII}, and SunPy \citep{sunpy}. This work was supported by NASA grants 80NSSC22K0202 and 80NSSC17K0598.
\end{acks}